\documentclass[%
 aip,
 amsmath,amssymb,
 reprint,%
]{revtex4-1}

\usepackage{graphicx}
\usepackage{dcolumn}
\usepackage{bm}
\usepackage{siunitx}
\usepackage[utf8]{inputenc}
\usepackage[T1]{fontenc}
\usepackage{mathptmx}
\usepackage{etoolbox}

\makeatletter
\def\@email#1#2{%
 \endgroup
 \patchcmd{\titleblock@produce}
  {\frontmatter@RRAPformat}
  {\frontmatter@RRAPformat{\produce@RRAP{*#1\href{mailto:#2}{#2}}}\frontmatter@RRAPformat}
  {}{}
}%
\makeatother
\begin{document}


\title[]{Light-Driven Janus Rafts Transport Nearby Oil Droplets at an Air--Water
Interface}
\author{Airi N. Kato}
\affiliation{ 
 Univ. Bordeaux, CNRS, LOMA, UMR 5798, F-33405 Talence, France
}%
 \affiliation{School of Interdisciplinary Sciences, Meiji University, Tokyo 164-8525, Japan}
 \email{airi@meiji.ac.jp}
\author{Xiang Wang}
\affiliation{ 
 Univ. Bordeaux, CNRS, LOMA, UMR 5798, F-33405 Talence, France
}%
\affiliation{School of Mathematics, Statistics and Mechanics, Beijing University of Technology, Beijing 100124, China}

\author{Jean-Michel Rampnoux}
\affiliation{ 
 Univ. Bordeaux, CNRS, LOMA, UMR 5798, F-33405 Talence, France
}%
\author{Hamid Kellay}%
\affiliation{ 
 Univ. Bordeaux, CNRS, LOMA, UMR 5798, F-33405 Talence, France
}%
 \email{hamid.kellay@u-bordeaux.fr}




\date{\today}

\begin{abstract}
Droplets can not only confine active particles but also serve as cargo transported by them. We report a mode of active cargo transport in which light-driven Janus-particle rafts propel nearby oil droplets along an air--water interface. The raft and droplet exhibit correlated intermittent motion, and droplet transport persists even when they are separated by an optically resolved gap. By controlling the illumination position, we can steer the transported droplet and induce its coalescence with another droplet. Our results demonstrate how active colloidal assemblies can transport and manipulate liquid cargo through interfacial coupling.
\end{abstract}

\maketitle


\section{\label{sec:intro}Introduction}
Active particles confined within soft compartments, such as droplets, vesicles, and deformable membranes, provide model systems for studying the interplay between nonequilibrium activity and soft boundaries~\cite{Sanchez2012,adkins_dynamics_2022,xie_activity_2022,kokotSpontaneousSelfpropulsionNonequilibrium2022,Sakamoto2022,Sakuta2023,vutukuri_active_2020,takatori2020active}. Unlike rigid confinement, soft boundaries can deform in response to internal activity and, in turn, modify the dynamics of the enclosed particles~\cite{paoluzzi2016shape,reighSwimmingCageLowReynoldsnumber2017,Kato2025}. Furthermore, the enclosing compartment itself can become mobile, acting as cargo transported by its internal active components. While active colloids have been used to transport external cargo~\cite{Boymelgreen2018,Demirors2018}, the propulsion of enclosing compartments has also been demonstrated in systems ranging from self-propelled robots within flexible boundaries~\cite{deblais_boundaries_2018,boudet2021collections} to bacteria-driven vesicles~\cite{le_nagard_encapsulated_2022}, active droploids~\cite{grauerActiveDroploidsa}, and simulated flexible confinement with active rods~\cite{Schonhofer2025}. These examples highlight the coupling between internal active motion, boundary deformation, and the transport of soft compartments.
In addition, coupled motion of active and passive objects has also been
observed in colloidal systems and in systems driven by
surface-tension gradients~\cite{ishikawa2022}.
Here, we consider a related situation in which the passive
object is a deformable liquid droplet at a fluid interface.

In our previous studies, we investigated light-driven Janus particles confined in thin, lens-shaped oil droplets floating at an air--water interface. A single Janus particle (JP) exhibited periodic or irregular trajectories due to its coupling with the droplet's thickness profile, while the droplet remained essentially stationary~\cite{Kato2025}. When several Janus particles assembled into a rigid raft in a surfactant-laden droplet, the droplet itself became mobile~\cite{kato2026arxiv}. We demonstrated that the raft's nonreciprocal dynamics generate effective swimming strokes that propel the enclosing droplet. These observations illustrate how a liquid interface can act both as a confining boundary that controls particle motion and as a deformable cargo driven by internal activity.

Here, we report a distinct mode of cargo transport in which light-driven Janus-particle rafts move beyond their initially confining oil droplets and subsequently transport nearby droplets along an air--water interface. Unlike our previous study, where the active raft propelled the droplet from within~\cite{kato2026arxiv}, the present experiments reveal that droplet transport can persist even when the raft is separated from the optically resolved droplet boundary. By tracking the trajectories of the raft and droplet, we find that their motions exhibit correlated intermittent bursts, suggesting a dynamical coupling between the active raft and its liquid cargo. We also observe
an overall reduction in the size of the optically resolved lens
during transport. As discussed below, this apparent shrinkage
may reflect redistribution of oil into an optically unresolved
thin layer or surfactant-mediated removal of oil from the
macroscopic lens; the present measurements do not distinguish between these possibilities. Furthermore, by controlling the illumination position, we demonstrate that the raft can steer the droplet and bring it into contact with another droplet, resulting in coalescence.  These observations highlight a mode of active cargo transport in which a localized, externally controllable source of activity can mobilize and manipulate liquid droplets. Such controlled droplet transport and coalescence may offer opportunities for interfacial cleaning, droplet collection, and microscale fluid manipulation.

\begin{figure*}[t]
    \centering
    \includegraphics[width=\linewidth]{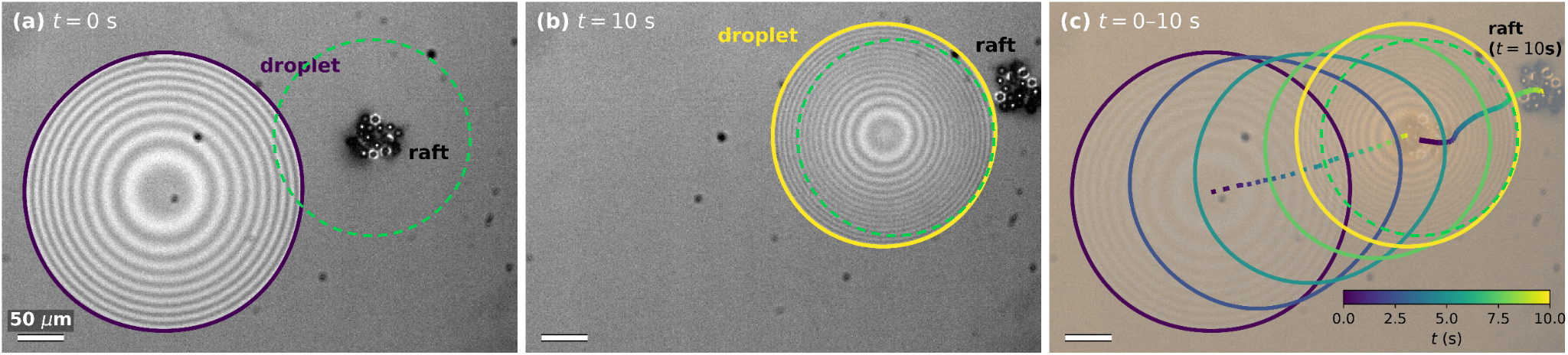}
    \caption{
    Representative cargo-transport event under fixed laser illumination
(\SI{190}{\milli\watt}) with the microscope stage held fixed (raft size $N=17$). The center of illumination was set at the initial position of the raft. The green dashed circle indicates the fixed top-hat illumination region of radius $\SI{108}{\micro\metre}$.
(a) Initial configuration at $t=0$ and
(b) final configuration at $t=10~\mathrm{s}$, showing the net
displacement of both the JP raft and the oil droplet.
The droplet contour is highlighted in each image.
(c) Superposition of the initial and final configurations with the
trajectories of the raft and droplet centroid.
The trajectories and droplet contours are color-coded by time, and
droplet contours at five representative times show the simultaneous
evolution of the droplet position, shape, and size during transport.
In (a)--(c), the fields of view are fixed. Scale bars are common.
    }
    \label{fig:cargo_snapshot}
\end{figure*}

\section{Method: Cargo-transport experiments}
\label{sec:methods_cargo}
The experimental system used for the cargo-transport measurements was
prepared following the same procedure as that used for the confined-raft
experiments \cite{kato2026arxiv}.
The self-propelled Janus particles were polystyrene spheres of radius
$a_{\mathrm{JP}}=\SI{5}{\micro\metre}$, half-coated with a metallic layer
\cite{Kato2025,xie_activity_2022}.
The particles were dispersed in dodecane containing
10mM surfactant ( AOT, bis(2-ethylhexyl) sulfosuccinate), at a concentration above the critical
micellar concentration
\cite{binks1991effects,kellay1992wetting}.
A droplet of this suspension was deposited on an ultrapure-water subphase
and divided into smaller lens-shaped droplets using a needle.
Several JPs enclosed within a droplet spontaneously assembled into a compact
raft at the oil--water interface. Because the
rafts form compact clusters of closely packed JPs, we use the
particle number $N$ as the characteristic measure of raft size.

The JP raft was activated by illumination with a top-hat laser beam
(wavelength \SI{532}{\nano\metre}, radius
\SI{108}{\micro\metre}) from above, as in our previous experiments
\cite{xie_activity_2022}. For reflection imaging, white LED illumination was spectrally filtered
around \SI{630}{\nano\metre} and introduced from below through the objective of the inverted microscope. Light reflected from the
thin oil film was collected through the same objective and directed to the camera. \SI{532}{\nano\metre} activation light was suppressed in the detection path by an optical filter, so that it
did not contribute appreciably to the recorded interference
images.
For the cargo-transport experiments, illumination was maintained for a
longer time than in the measurements of the confined orbital motions which we observed in our previous studies~\cite{Kato2025,kato2026arxiv} in a drop.
Under sustained illumination, the raft reproducibly escaped from its initially confining oil lens, eventually crossing the apparent lens boundary and staying outside the optically resolved droplet region (See Supplementary Video~S1). This configuration was sustained after turning the laser off. Here we use this interfacial raft as an initial state of the particle raft.
We then turned on the laser at $t=0$, followed the motion of the active raft together with the nearby
oil droplet, which we focused on in this paper. Once the raft has moved beyond the optically resolved oil lens, we expect its propulsion to remain governed by the thermally induced Marangoni mechanism identified in our previous work~\cite{Kato2025,kato2026arxiv}. Absorption of the light by the metallic caps locally heats the interface and generates a surface-tension gradient around the raft, producing a Marangoni stress that drives its motion~\cite{dietrich_microscale_2020}. Although the raft lies outside the optically resolved lens, a thin oil layer may remain associated with the particles, so that a similar interfacial propulsion mechanism can persist.

The dynamics were imaged from below using an inverted microscope
(Axio Observer, Zeiss).
For the long-time cargo-transport measurements reported here, images were
recorded at 20 frames per second.
The oil droplets were readily identified by the concentric interference
fringes generated by their thin lens-like geometry. Radial thickness profiles and contact angles reconstructed
from these fringes are reported in Supplementary Fig.~S1. The mean contact angle was $\langle \theta_C \rangle= 1.54^\circ\pm0.02^\circ$.

The position of the JP raft was determined from the centroid of the dark
particle cluster.
The droplet center and contour were obtained from the outer boundary of the
visible interference pattern.
The droplet size was characterized by its area-equivalent diameter,
$D_d = 2\sqrt{\frac{A}{\pi}}$,
where $A$ is the projected droplet area.
The instantaneous particle--droplet separation $d$ was defined as the
minimum distance between the boundary of the JP raft and the reconstructed
droplet contour.
The raft and droplet speeds, denoted by $v_p$ and $v_d$, respectively,
were obtained from the time derivatives of their centroid trajectories.
For the short event in Fig.~2(a), every
acquired frame was analyzed, corresponding to a temporal interval of 0.05 s. For the other four events (b--e), the trajectories
and droplet contours were analyzed every 10 frames, corresponding to 0.5 s. Before differentiation, the tracked coordinates were smoothed using a second-order Savitzky--Golay filter with a target window of approximately 0.5~s. We recorded five fixed-stage cargo-transport events for quantitative analysis and two additional steering events. In all seven recorded events, the neighboring droplet was transported together with the raft. These measurements were not designed as a statistical survey, and we therefore do not assign a transport probability from the present dataset. Based on the spatial calibration of 1.0624~pixels/$\mu$m,
the velocity resolution estimated from the ratio of the pixel
size to the temporal sampling interval is approximately
$19~\mu$m\,s$^{-1}$ for Fig.~2(a) and
$1.9~\mu$m\,s$^{-1}$ for Figs.~2(b--e).
Assuming a one-pixel uncertainty in locating each boundary at maximum,
the uncertainties in $D_d$ and $d$ are estimated to be
approximately $1.9~\mu$m.

\section{Cargo transport by an active raft near a thin droplet}
\label{sec:cargo_transport}

We next turn to a distinct transport mode in which an illuminated Janus-particle raft drives the motion of a nearby thin droplet. In this configuration, the raft is located at the air--water interface in the vicinity of a thin droplet, and laser illumination is applied to the raft. Rather than just self-propel, the raft can entrain and transport the neighboring droplet, leading to a coupled dynamics of the raft and the droplet. This phenomenon provides a simple realization of cargo transport mediated by an active interfacial object.

Figure~\ref{fig:cargo_snapshot} presents representative examples of this dynamics. Panel (a) and (b) show the initial and final configurations, respectively, illustrating the net displacement of both the particle raft and the droplet during the observation time. Figure  ~\ref{fig:cargo_snapshot} (c) shows the superimposed initial and final images together with the trajectories of the centroids of the particle raft and the droplet, with color indicating time progression. We also overlay the droplet contours at several representative times in order to visualize shrinkage of the droplet during transport. The corresponding movie is provided as Supplementary Video~S2.

\begin{figure*}[t]
    \centering
    \includegraphics[width=\textwidth]{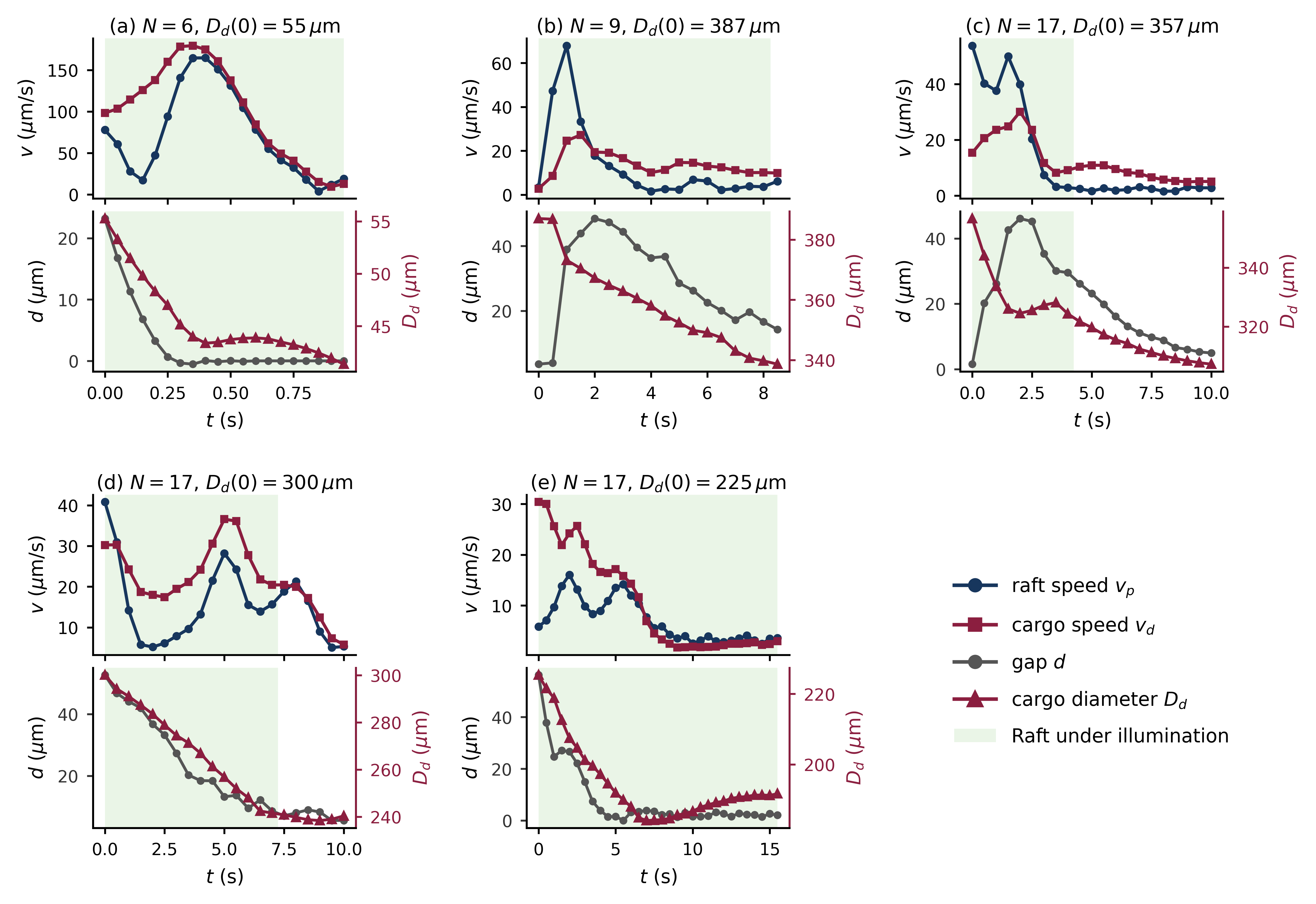}
    \caption{
Time-series characterization of five cargo-transport events. For each event, the upper subpanel shows the raft speed $v_p(t)$ and cargo-droplet speed $v_d(t)$, while the lower subpanel shows the optically resolved raft--droplet gap $d(t)$ (left axis) and the cargo-droplet diameter $D_d(t)$ (right axis). The raft particle number $N$ and initial droplet diameter $D_d(0)$ are indicated for each event. Green shading denotes the time during which the raft remains within the fixed illumination region. Panel (d) corresponds to the event shown in Fig.~\ref{fig:cargo_snapshot}. The cargo droplet remains mobile at finite optically resolved separation, while $D_d(t)$ shows an overall decrease during transport.
    }
    \label{fig:cargo_timeseries}
\end{figure*}

Qualitatively, the raft and the droplet move in a correlated manner: when the raft undergoes a rapid displacement, the droplet also responds and moves over a similar time interval. At the same time, the droplet does not remain static in shape or size. Instead, its size gradually decreases during the process, while its contour remains smooth and only weakly distorted. The raft generally moves ahead of the transported droplet, which rules out a simple picture in which the
raft mechanically pushes the droplet from behind. The weak
deformation of the macroscopic droplet contour provides no
evidence for strong direct mechanical dragging at the visible droplet boundary. However, coupling mediated by a subresolution oil layer or wetting around the raft cannot be excluded; we therefore describe the observations more generally as interfacial coupling between the raft and the cargo droplet.

To quantify this behavior, we extracted the particle and droplet trajectories, their instantaneous speeds, the droplet size, and the minimum particle--droplet separation. The resulting time series for several samples are summarized in Fig.~\ref{fig:cargo_timeseries}. The raft and cargo velocities exhibit correlated variations in most events, while cargo motion persists across a finite optically resolved gap. Additional analyses in Supplementary Figs.~S2--S4 show that the instantaneous gap does not uniquely determine the cargo speed: neither $v_d$ nor $v_d/v_p$ exhibits a simple monotonic dependence on $d$, and no systematic dependence on $D_d$ is resolved within the present dataset.

The apparent separation should be interpreted as the distance between the raft and the optically resolved droplet contour, rather than necessarily as an oil-free gap. Although the raft can move beyond the optically resolved droplet boundary, this does not imply that it is completely disconnected from the oil phase. 

To probe oil outside this boundary, we performed fluorescence measurements using Nile Red in the oil phase (Supplementary Figs.~S5 and S6). Weak fluorescence is detectable outside the optically resolved lens in the AOT-containing system, and the corresponding intensity distribution develops a broader positive tail than in the surfactant-free control. These observations are consistent with the presence of a small amount of oil outside the macroscopic lens. They do not, however, establish that this oil forms a continuous film connecting the raft and cargo droplet, nor do they determine its thickness. We therefore cannot distinguish unambiguously between coupling through the surrounding interfacial flow and coupling involving a residual ultrathin oil layer.

Another feature of the measurements is an overall decrease of the optically resolved droplet diameter $D_d(t)$. Since $D_d$ is determined from the outer boundary of the interference pattern, it is not by itself a direct measurement of oil volume. In our previous work, we showed from the Young--Laplace equation that particle-free lens-shaped droplets at the air--water interface are well described by a quadratic thickness profile~\cite{Kato2025}. For a small and approximately constant contact angle $\theta_C$, this gives the volume $V_{\mathrm{lens}}$
\begin{equation}
V_{\mathrm{lens}}\simeq \frac{\pi\theta_C}{4}R^3
\propto D_d^3.
\end{equation}
Thus, the observed decrease in $D_d$ is consistent with a decrease in the volume of the optically resolved macroscopic lens. It does not, however, imply an equivalent loss of the total amount of oil, since oil may redistribute into an optically unresolved thin layer or be removed from the macroscopic lens through surfactant-mediated processes. We therefore refer to this observation as an apparent shrinkage of the optically resolved lens.

\begin{figure*}[t]
    \centering
    \includegraphics[width=\linewidth]{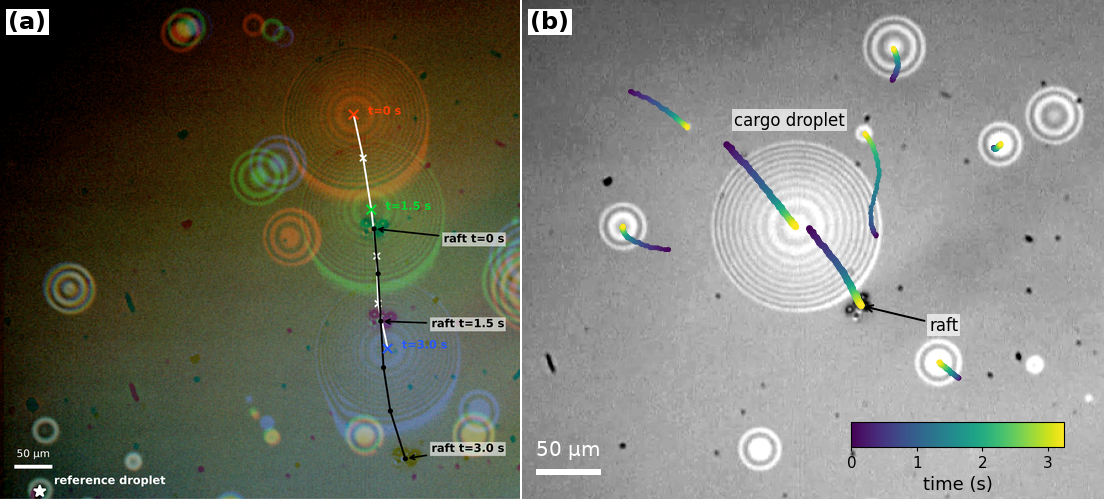}
   \caption{Directed cargo transport and motion of the surrounding interface.
(a) Reconstructed image of directed droplet transport from three translationally registered frames at $t=0$, $1.5$, and $3.0~\mathrm{s}$ in the Petri-dish frame. The microscope stage is translated manually under a fixed laser spot (\SI{245}{\milli\watt}) to maintain illumination of the active JP raft. A distant, non-transported droplet (star) serves as a reference for image registration. The trajectories of the cargo-droplet center (white crosses) and raft center (black dots) are also shown.
(b) Trajectories of the JP raft, cargo droplet, and surrounding oil droplets over $\Delta t=3.25~\mathrm{s}$ during the same steering experiment, shown in the Petri-dish frame and color-coded by time. Nearby droplets exhibit a structured motion relative to the distant reference droplets, providing qualitative evidence of a local perturbation of the surrounding interfacial flow.}
    \label{fig:cargo_movingstage}
\end{figure*}



Finally, we demonstrate that the direction of cargo transport can be
controlled externally over distances much larger than those accessible
in the fixed-stage experiments described above. In this experiment, the
laser spot is kept fixed in the microscope frame, while the microscope
stage is translated manually. Once the JP raft is activated, it
self-propels and would eventually leave the illuminated region if the
stage were kept fixed. We therefore manually translate the stage so as
to keep the raft within the illumination spot as well as the field of view. In this way, the activity of the
raft can be maintained while its position relative to the sample is
continuously changed, allowing the raft to transport the associated oil
droplet over a substantially longer distance across the Petri dish.

Figure~\ref{fig:cargo_movingstage} summarizes the directed-transport experiment and the accompanying motion of the surrounding interface. Figure~3(a) shows a three-second segment reconstructed in the Petri-dish frame. Because the microscope stage is moving, the raw image sequence does not directly represent motion in the Petri-dish frame. We therefore register the images using a distant, non-transported droplet as a reference. In the registered images, the reference droplet
remains nearly fixed, whereas the active raft and its associated cargo
droplet undergo a clear net displacement relative to it. This
demonstrates that the droplet is transported through the sample rather
than merely appearing to move as a consequence of the stage
translation. The three-second interval shown in Fig.~\ref{fig:cargo_movingstage}(a)
represents only a portion of the full manipulation; as shown in
Supplementary Video~S3, the raft can be kept under illumination and used
to transport the droplet over a much longer distance.

The imposed transport also perturbs the surrounding interface. Using small surrounding oil droplets as qualitative tracers after registration to the Petri-dish frame, we find that droplets located laterally to the transported cargo move approximately opposite to the cargo-transport direction, whereas droplets behind the cargo tend to move in the same direction [Fig.~3(b)]. This structured motion differs from the lateral disturbance flow expected around a passively translated object in a Stokes fluid and is qualitatively consistent with a more complex, Marangoni-like interfacial flow, although the present measurements do not identify the mechanism unambiguously.
By manually
steering the stage, the active raft can thus guide its cargo toward
different regions of the Petri dish. Upon encountering another droplet,
the transported droplet can coalesce with it to form a single larger
droplet. A representative coalescence sequence is shown in Supplementary Fig.~S7, where two initially distinct droplets merge into a single droplet within less than one second. The active raft therefore provides not only a means of
transporting liquid cargo, but also a simple way to collect, steer, and
merge droplets at a fluid interface.

Unlike many self-propelled Marangoni droplets, where directed motion emerges through spontaneous symmetry breaking of interfacial flows or surface-tension distributions~\cite{Nagai2007,Jahangir2025,Suda2021}, the present system involves a localized source of activity: a light-driven Janus raft moving ahead of the droplet. More broadly, composition-induced surface-tension gradients can drive
directional droplet motion through Marangoni flows
~\cite{ShimizuTanaka2015}. A related thermal Marangoni propulsion mechanism has been demonstrated in light-driven colloidal swimmers consisting of a light-absorbing particle coupled to an oil droplet~\cite{ben_zion_cooperation_2022}. 

A thermal Marangoni contribution is quantitatively compatible with the observed cargo velocities. A temperature variation $\Delta T$ over a characteristic interfacial length $L$ produces a Marangoni stress $\tau_M$ of order
\begin{equation}
\tau_M\sim |\nabla_s\gamma|\sim\left|\frac{d\gamma}{dT}\right|\frac{\Delta T}{L},
\end{equation}
and balancing this stress with viscous stress gives a characteristic velocity
\begin{equation}
U_M\sim\left|\frac{d\gamma}{dT}\right|\frac{\Delta T}{\eta},
\end{equation}
where $\eta_o$ is the viscosity.
As discussed in our previous work~\cite{Kato2025}, this scaling gives velocities of order $1~\mathrm{cm\,s^{-1}}$ for a temperature difference of order $1~\mathrm{K}$. The cargo velocities measured here, $v_d\sim10$--$100~\mu\mathrm{m\,s^{-1}}$, therefore correspond to an effective temperature difference of only $\Delta T_{\mathrm{eff}}\sim10^{-3}$--$10^{-2}~\mathrm{K}$. Using the same single-particle optical-heating estimate of Dietrich et al.~\cite{dietrich_microscale_2020} as in our previous analysis for a $5~\mu\mathrm{m}$-radius JP with a $100~\mathrm{nm}$ gold hemispherical cap gives a local temperature rise of order several kelvin ($\Delta T\simeq2.8$--$7.3~\mathrm{K}$) over the illumination range used here. Taking $\eta\sim10^{-3}~\mathrm{Pa\,s}$ and $L\sim10$--$100~\mu\mathrm{m}$ gives a corresponding stress scale $\tau_M\sim10^{-4}$--$10^{-2}~\mathrm{Pa}$, where \(\gamma\) is the relevant interfacial tension. Thus, only a small fraction of the local temperature variation needs to persist over the raft--cargo separation to generate a flow of the measured magnitude. For the usual negative temperature coefficient of interfacial tension, the surface flow is directed from the hotter side toward the colder side, while thermocapillary migration of the lens is toward the hotter region, i.e. toward the raft in the present geometry.

These estimates support thermal Marangoni forcing as a plausible contribution but do not establish it as the unique mechanism. Local heating may also redistribute AOT and generate a solutal Marangoni stress, and thermal and solutal contributions may coexist. The structured tracer motion in Fig.~3(b) is qualitatively consistent with such a Marangoni-like flow.


\section{Conclusion}
In conclusion, we have demonstrated that light-driven Janus-particle rafts can transport oil droplets along an air--water interface, extending their role from active particles confined within droplets to mobile carriers of liquid cargo. The raft and droplet exhibit correlated burst-like motion, and transport persists across an optically resolved gap, consistent with interfacial coupling between the raft and droplet, although coupling involving an unresolved thin oil layer cannot be excluded. Furthermore, the direction of transport can be controlled by illumination, allowing droplets to be brought together and merged. These findings illustrate how localized active motion can be used to transport and manipulate liquid droplets at fluid interfaces, with potential applications in droplet collection and interfacial microfluidics.

\section{Supplementary Material}
See the supplementary material for additional quantitative analyses and control observations. Supplementary Fig.~S1 reports the reconstructed droplet-thickness and contact-angle profiles; Figs.~S2--S4 show the raft--cargo velocity cross-correlation and the dependences on the optically resolved gap and droplet diameter; Figs.~S5 and S6 present reflection/fluorescence observations and fluorescence-intensity distributions outside the optically resolved droplet boundary; Fig.~S7 shows a droplet-coalescence sequence. The supplementary material also contains three videos. Video~S1 shows the raft moving beyond the optically resolved boundary of its initially confining droplet, Video~S2 shows cargo transport under fixed illumination, and Video~S3 demonstrates steering of droplet transport under controlled illumination.

\begin{acknowledgments}
We acknowledge the support of the French Agence
Nationale de la Recherche (ANR), under Grant No. ANR-22-CE06-0007-02. 
\end{acknowledgments}

\appendix

\bibliography{aipsamp}

\end{document}


\title{Supplementary Information:\\ ``Light-Driven Janus Rafts Transport Nearby Oil Droplets at an Air–Water
Interface''}

\maketitle
\today

\hfill{\small{Airi N. Kato, Xiang Wang, Jean-Michel Rampnoux, Hamid Kellay}}

\begin{itemize}
    \item {\bf Supplemental Video S1} \url{S1_deconfinement.mov} A light-activated Janus-particle raft confined in a droplet finally moves outside the optically resolved boundary of its initial dodecane lens under 199mW. Play at two times speed.
    \alttext{A light-activated Janus-particle raft moves
from inside a thin oil lens to beyond its optically
resolved boundary during sustained laser illumination.}
    \item {\bf Supplemental Video S2} \url{S2_cargo_fixed.mov} A light-activated Janus-particle raft moves outside the optically resolved boundary of its initial dodecane lens and entrains a nearby oil droplet. A fixed laser spot (190mW) is overlaid as a green circle. Real-speed playback.
    \alttext{Under fixed laser illumination, an active Janus-particle raft outside its initial oil lens moves along the air-water interface and transports a neighboring oil droplet.}
    \item {\bf Supplemental Video S3} \url{S3_cargo_movingstage.mov} 
    Steering of droplet transport by controlled illumination (245mW). During this procedure, the stage is continuously adjusted so that the active Janus-particle raft remains within the top-hat laser spot of radius \(108~\mu\mathrm{m}\). Real-speed playback.
    \alttext{Manual translation of the microscope stage maintains illumination of an active Janus-particle raft, allowing the raft to steer a neighboring oil droplet across the air-water interface.}

\end{itemize}

\FloatBarrier

\section{Droplet profile and contact angles}
The radial thickness profiles of the oil droplets were
reconstructed from the interference fringes. The bright
fringes were assigned consecutive interference orders,
starting from the outermost fringe, and converted into
the local oil thickness using
\begin{equation}
    h_m = \frac{m\lambda}{2n_{\mathrm{oil}}},
\end{equation}
where $\lambda = 630$ nm is the observation wavelength,
$n_{\mathrm{oil}} = 1.42$ is the refractive index of
dodecane, and $m=1,2,3,\ldots$ is the fringe order.

\begin{figure*}[h]
    \centering
    \includegraphics[height=0.30\textwidth]
        {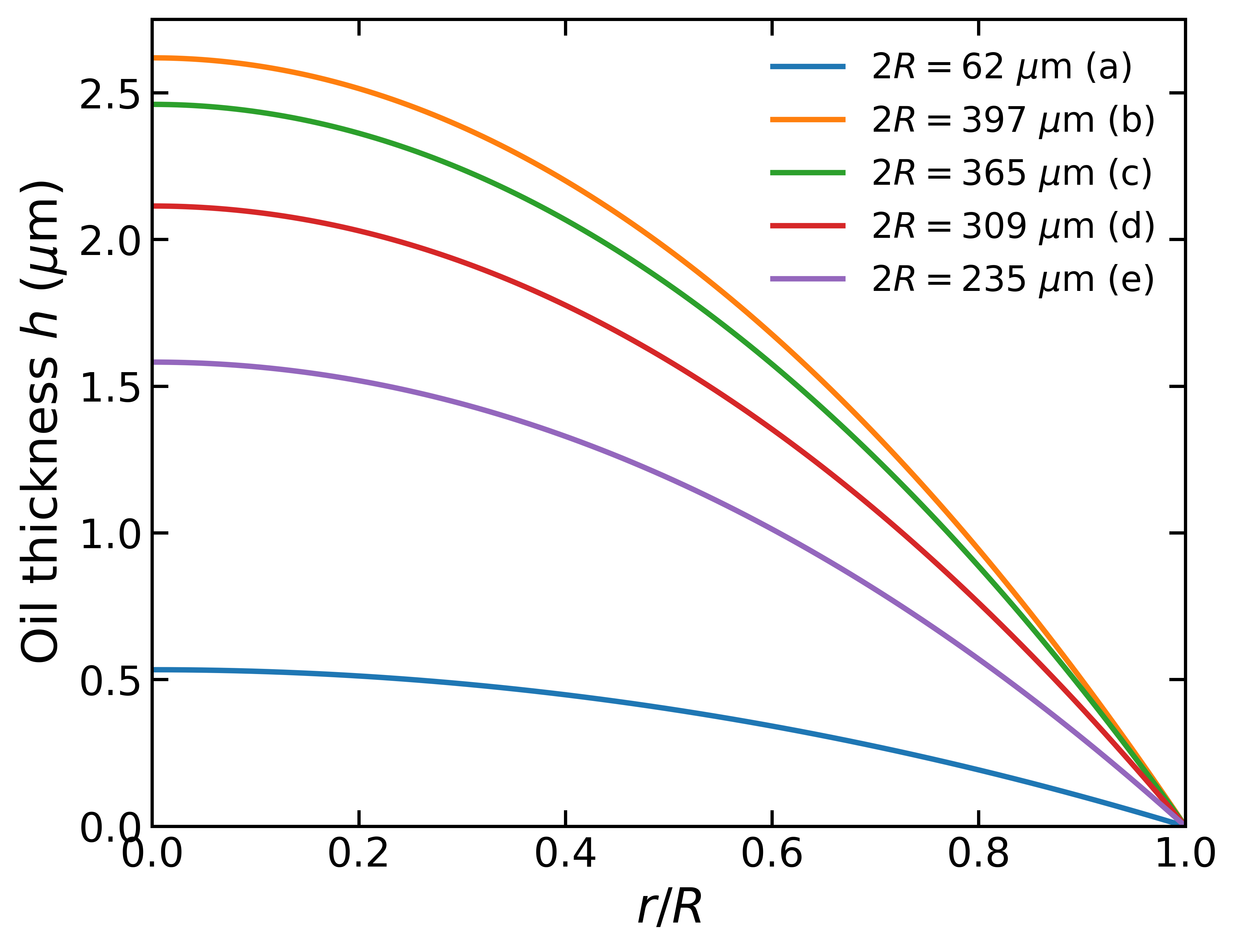}
    \hfill
    \includegraphics[height=0.30\textwidth]
        {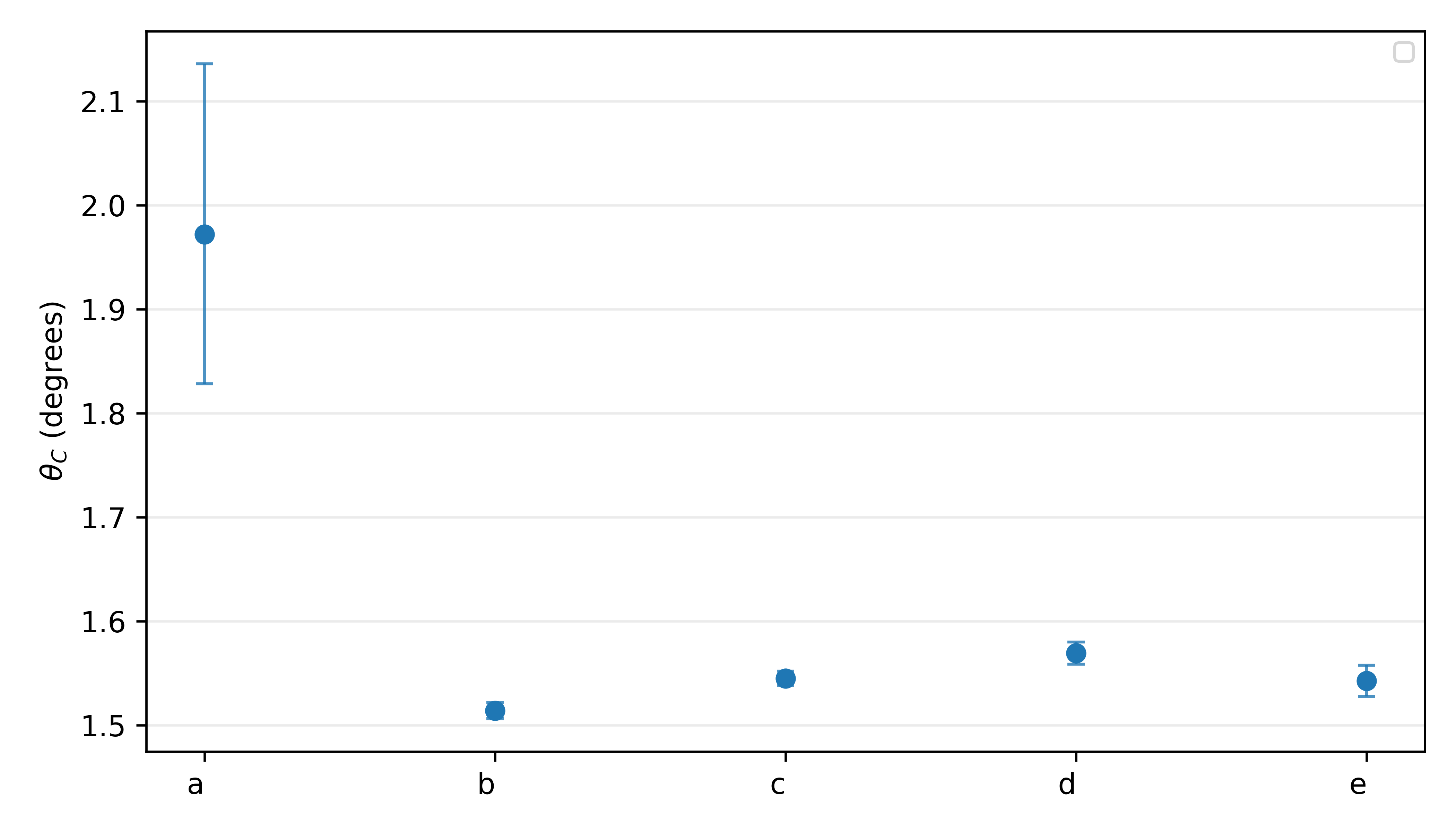}

    \caption{
    Radial profiles of lens-shaped oil droplets at the
    air--water interface, analyzed in Fig.~2 in the main text.
    (Left) Oil thickness $h(r)$ as a function of the
    normalized radial position $r/R$, where $R$ is the
    droplet radius. The droplet diameters $2R$ are
    indicated in the legend.
    (Right) Corresponding radial profiles of the local
    angle $\theta(r)$, calculated from the fitted thickness
    profiles assuming symmetry between the upper and
    lower oil interfaces.
    The contact angle $\theta_C$ is determined from the
    extrapolated slope at the droplet edge ($r/R=1$).
    }
    \label{fig:droplet_profiles}
    \alttext{Paired line plots show reconstructed oil-lens
    thickness and local angle versus normalized radial
    position for five droplets. The mean edge contact
    angle for the four larger droplets is 1.54 degrees,
    with a standard deviation of 0.02 degrees.}
\end{figure*}

Figure~\ref{fig:droplet_profiles} shows the reconstructed
thickness profiles $h(r)$ as a function of the normalized
radial position $r/R$, together with the corresponding
local contact-angle profiles.

Assuming symmetric upper and lower oil interfaces,
the contact angle is calculated as
\begin{equation}
    \theta_C =
    2\tan^{-1}\left(
        \frac{1}{2}
        \left|\frac{\mathrm{d}h}{\mathrm{d}r}\right|
    \right)\vert_{r=R}.
\end{equation}
The smallest droplet [droplet (a)]
was excluded from the calculation of the mean contact
angle because only two interference fringes could
be resolved, making the reconstruction of the thickness
profile and the estimation of the edge slope less
reliable.

For the remaining droplets, the mean contact angle is
\begin{equation}
    \boxed{
    \langle\theta_C\rangle =
    1.54^\circ
    \pm 0.02^\circ
    }
\end{equation}
where the uncertainty represents the standard deviation
among the four droplets.
\section{Additional analysis of cargo-transport dynamics}

We performed additional analyses of the five cargo-transport events shown in Fig.~2 to examine the temporal correlation between the raft and cargo motion and possible dependences on the raft--droplet separation and cargo-droplet size.

\subsection{Temporal correlation between raft and cargo velocities}

To quantify the temporal relationship between the raft and cargo-droplet motion, we calculated the cross-correlation between the raft speed $v_p(t)$ and the cargo-droplet speed $v_d(t+\tau)$. A linear temporal trend was removed from each velocity time series before calculating the correlation. The resulting correlation functions are shown in Fig.~S2.

The raft and cargo velocities exhibit correlated variations in most of the recorded events. However, the position of the correlation maximum varies among the individual measurements. Moreover, the temporal resolution is $0.05~\mathrm{s}$ for event 1 and $0.5~\mathrm{s}$ for events 2--5. We therefore do not assign a characteristic response time from the present measurements.

\begin{figure}[t]
    \centering
    \includegraphics[width=\linewidth]{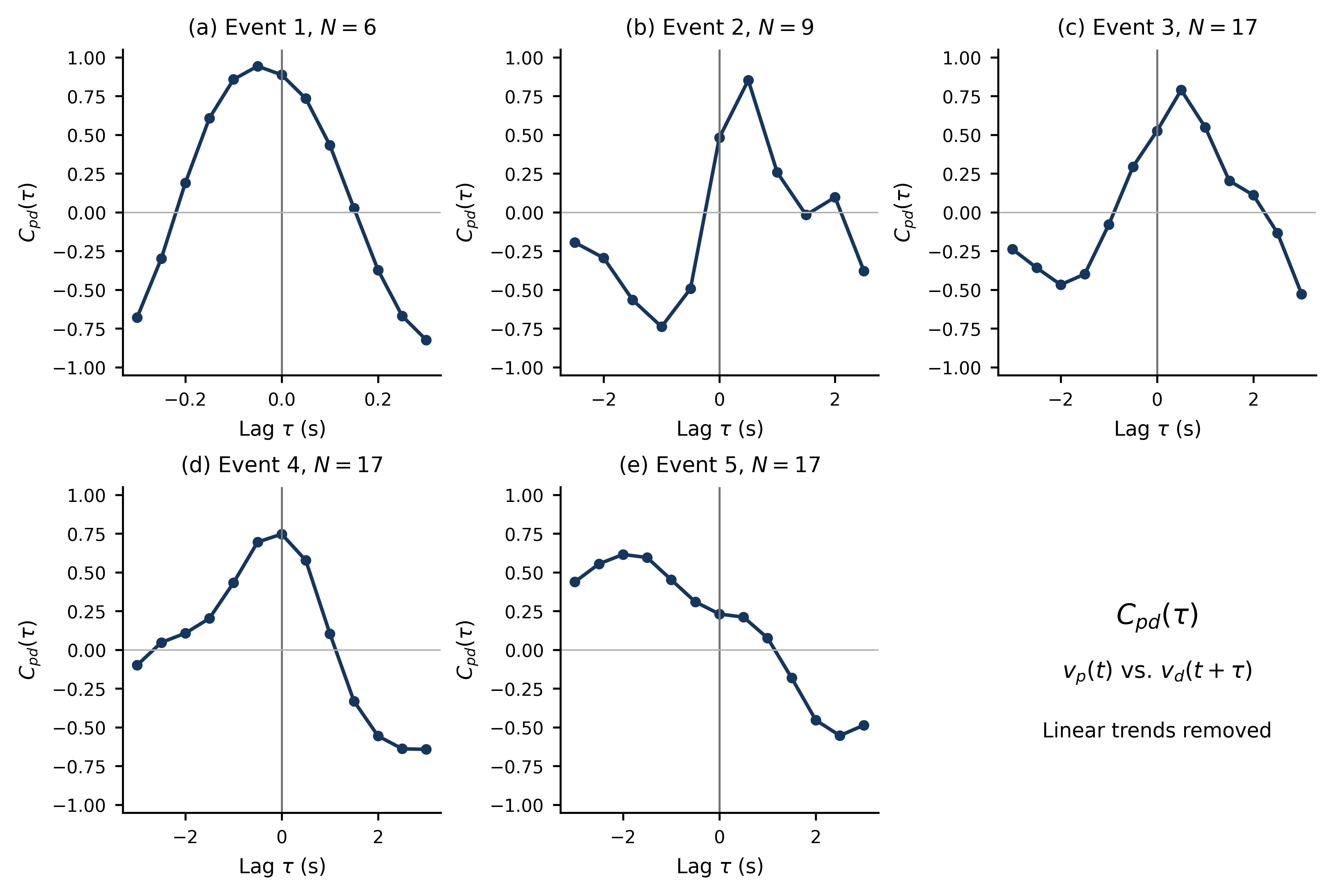}
    \caption{
    Cross-correlation between the raft and cargo-droplet velocities for the five transport events shown in Fig.~2. The correlation $C_{pd}(\tau)$ is calculated between $v_p(t)$ and $v_d(t+\tau)$ after removal of a linear temporal trend from each velocity time series.
    }
    \label{fig:S_crosscorr}
    \alttext{Cross-correlation plots compare the raft and cargo-droplet speeds as a function of time lag for five transport events. Most events exhibit correlated speed variations, but the positions of the correlation maxima differ between events.}
\end{figure}

\subsection{Dependence on the raft--droplet separation}

Figure~S3 shows the cargo-droplet velocity $v_d$ and the velocity ratio $v_d/v_p$ as functions of the optically resolved raft--droplet gap $d$. No simple monotonic decrease of $v_d$ with increasing $d$ is observed across the five events. In several individual trajectories, the cargo velocity and the gap instead increase or decrease together during part of the measurement.

Thus, within the present dataset, the instantaneous gap does not uniquely determine the cargo velocity. The raft--cargo interaction is therefore not captured by a simple quasi-static relation of the form $v_d=v_d(d)$. The temporal evolution of the system must also be taken into account.

\begin{figure}[t]
    \centering
    \includegraphics[width=\linewidth]{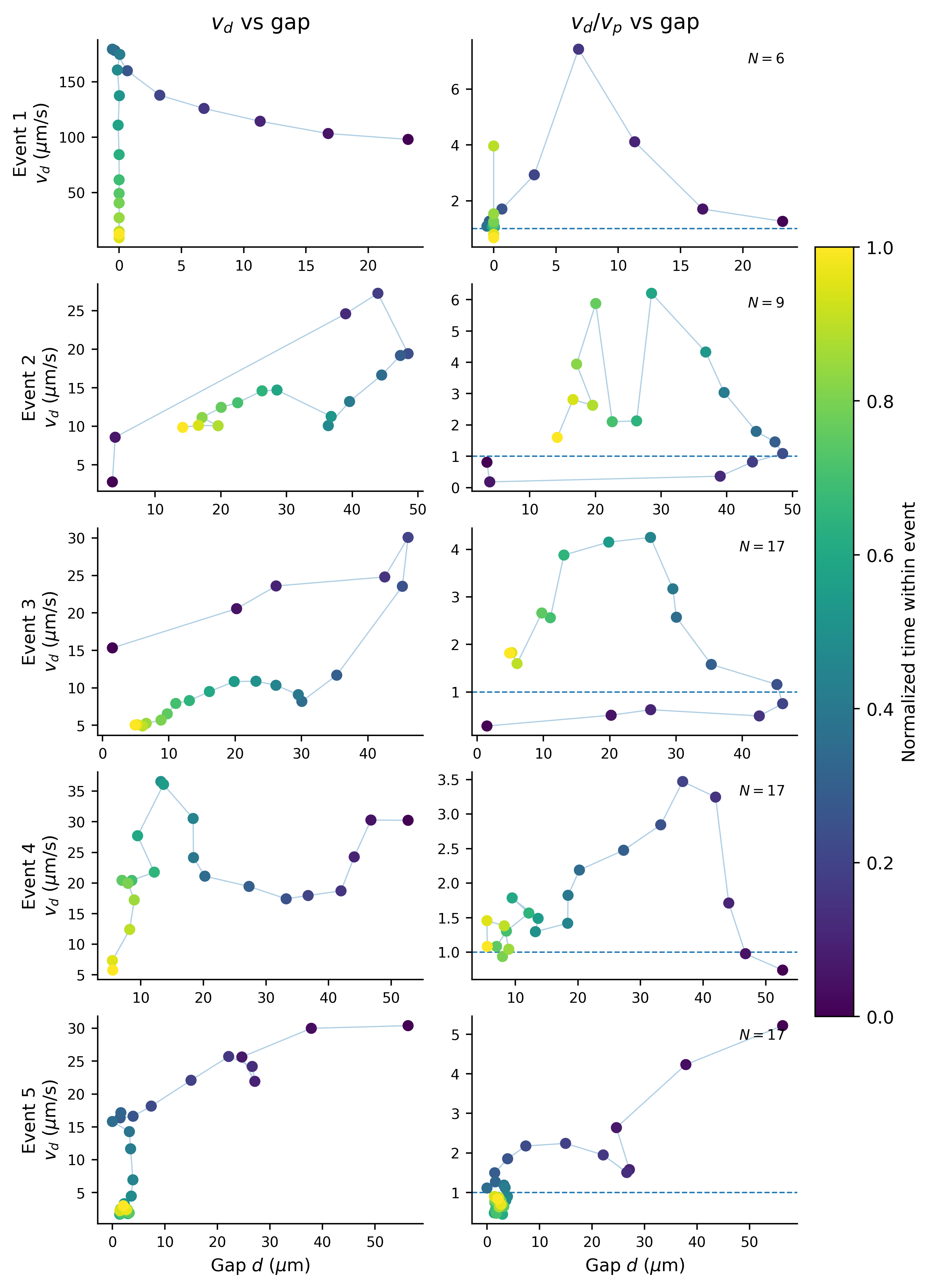}
    \caption{
    Dependence of the cargo transport on the optically resolved raft--droplet gap $d$. The cargo-droplet speed $v_d$ and the ratio $v_d/v_p$ are plotted as functions of $d$ for the five events shown in Fig.~2. The point color indicates the progression of time within each event.
    }
    \label{fig:S_gap}
    \alttext{Time-coded scatter plots show cargo-droplet speed and the ratio of cargo to raft speed versus the optically resolved gap. The measured values do not follow a common monotonic dependence on separation across the five transport events.}
\end{figure}

\FloatBarrier
\subsection{Dependence on cargo-droplet size}

We also examined the relation between the cargo-droplet velocity and droplet diameter $D_d$ (Fig.~S4). Although $D_d$ decreases during individual transport events, comparison between the five events does not reveal a systematic dependence of the characteristic cargo velocity on droplet size.

The measurements also involve rafts containing different numbers of Janus particles, $N=6$, $9$, $17$, $17$, and $17$, respectively. Since the raft size and the associated active forcing are not independently controlled in this dataset, the present measurements do not permit the dependence on $D_d$ to be isolated from other event-to-event variations.

\begin{figure}[t]
    \centering
    \includegraphics[width=\linewidth]{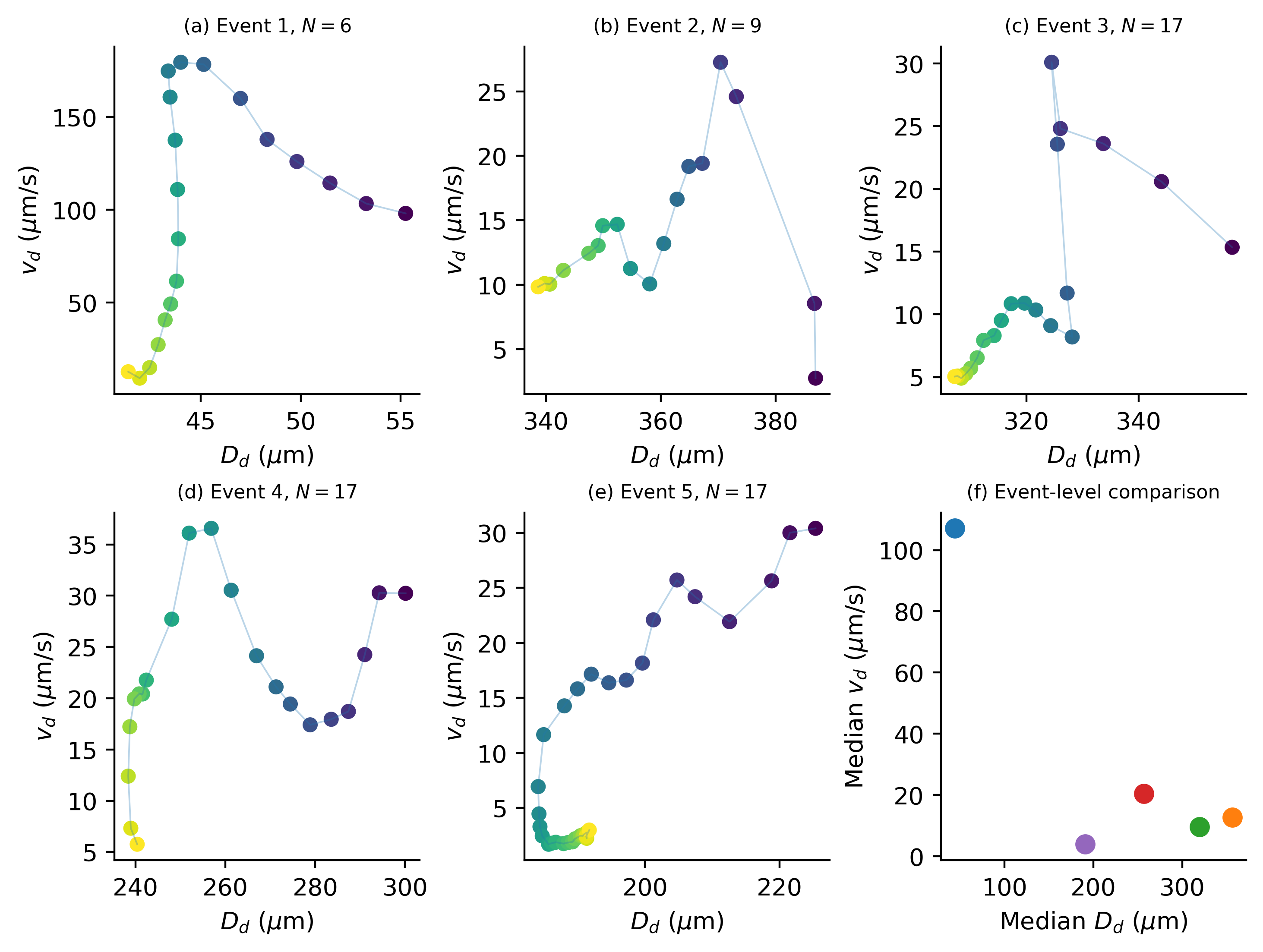}
    \caption{
    Cargo-droplet speed as a function of the droplet diameter $D_d$ for the five transport events shown in Fig.~2. The final panel compares characteristic droplet sizes and velocities between the individual events.
    }
    \label{fig:S_size}
    \alttext{Plots compare cargo-droplet speed with droplet diameter within individual transport events and summarize characteristic speeds and diameters across events. No systematic dependence of characteristic transport speed on droplet diameter is resolved in these measurements.}
\end{figure}

\FloatBarrier
\section{Fluorescence observation of oil outside the optically resolved droplet boundary}

\begin{figure}[h]
    \centering
    \includegraphics[width=0.6\columnwidth]
        {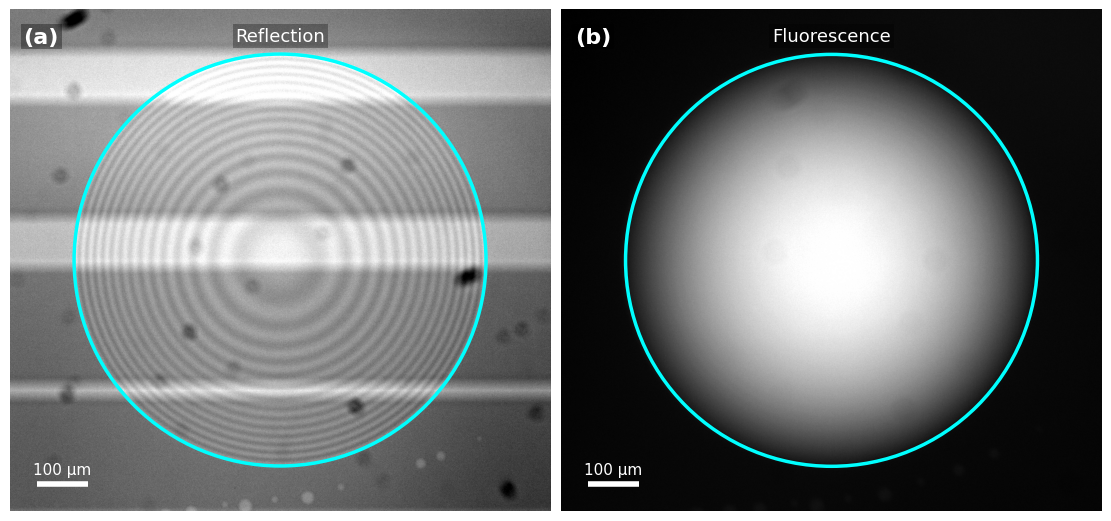}
    \caption{
    Reflection and fluorescence observations of an oil droplet
    containing Nile Red.
    (a) Reflection image showing the interference fringes of the
    optically resolved dodecane droplet containing $10~\mathrm{mM}$ AOT.
    (b) Corresponding fluorescence image.
    The cyan circles indicate the optically resolved droplet boundary.
    In addition to the strong fluorescence from the droplet interior,
    weak fluorescence is visible outside this boundary.
    }
    \label{fig:nilered_images}
    \alttext{Paired reflection and fluorescence microscopy images show an AOT-containing oil lens labeled with Nile Red. Fluorescence is strongest within the boundary identified from the interference fringes, with a weaker signal visible outside that boundary.}
\end{figure}

To examine whether a small amount of oil may remain outside the
optically resolved droplet boundary, we performed fluorescence
observations using Nile Red dissolved in the oil phase.
Figure~\ref{fig:nilered_images} shows representative reflection and
fluorescence images obtained for the same oil composition used in the
cargo-transport experiments, namely dodecane containing
$10~\mathrm{mM}$ AOT. The optically resolved droplet boundary identified
from the reflection image is indicated by the cyan circle.

In the fluorescence image, the strongest signal is observed inside the
oil droplet, as expected from the preferential partitioning of Nile Red
into the oil phase. A weak fluorescence signal is also detectable
outside the optically resolved droplet boundary. This observation
suggests that a small amount of oil may be present outside the
macroscopic lens, below the resolution at which a distinct droplet
boundary can be identified in reflection imaging.

\begin{figure}[t]
    \centering
    \includegraphics[width=0.6\columnwidth]
        {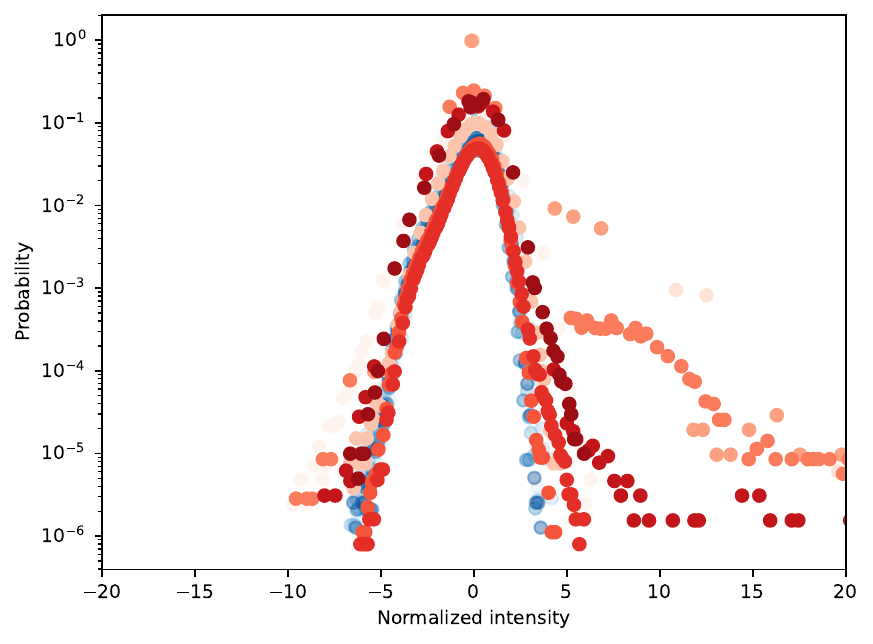}
    \caption{
    Distribution of normalized fluorescence intensity measured in
    regions containing no optically resolved oil droplets.
    Blue symbols correspond to the surfactant-free system, whereas red
    symbols correspond to samples containing AOT. Different shades within each color correspond to different images.
    The measurements shown for the two conditions were obtained from
    different regions.
    In the presence of AOT, the distribution develops a broader
    positive-intensity tail, consistent with an increased amount of
    Nile-Red-containing oil outside the optically resolved droplets.
    }
    \label{fig:nilered_histogram}
    \alttext{Fluorescence-intensity distributions for regions without optically resolved droplets compare surfactant-free and AOT-containing samples. The AOT-containing samples exhibit a broader tail toward high normalized intensities than the surfactant-free samples.}
\end{figure}

To compare this signal with a surfactant-free system, we further
analyzed the fluorescence-intensity distributions in regions containing
no optically resolved droplets. Figure~\ref{fig:nilered_histogram}
compares the normalized fluorescence-intensity distributions measured
in surfactant-free samples and in samples containing AOT. The
surfactant-containing samples exhibit a broader distribution toward
positive normalized intensities, including a pronounced high-intensity
tail that is absent or substantially weaker in the surfactant-free
control. This difference is consistent with the presence of a small
amount of Nile-Red-containing oil in the nominally droplet-free region
when AOT is present.

We emphasize that these fluorescence measurements do not establish that
the oil outside the optically resolved droplet forms a continuous film,
nor do they provide a quantitative measurement of its thickness.
Nevertheless, they show that the apparent optical gap between the JP
raft and the cargo droplet cannot necessarily be interpreted as a
completely oil-free region.

\FloatBarrier
\section{Droplet coalescence during directed transport}

\begin{figure*}[h]
    \centering
    \includegraphics[width=0.95\textwidth]
        {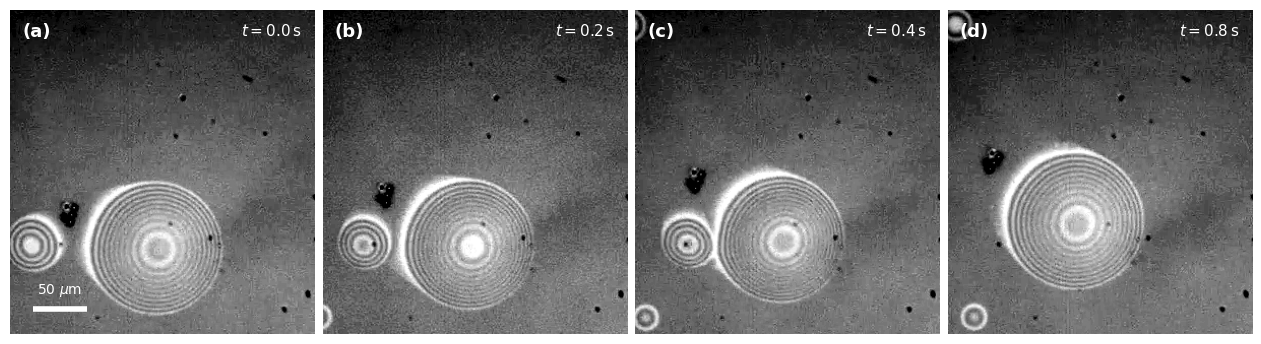}

    \caption{
    Coalescence of the transported cargo droplet with a neighboring oil
    droplet during the steering experiment.
    Images are shown at $t=0$, $0.2$, $0.4$, and $0.8~\mathrm{s}$
    relative to the beginning of the sequence ((a)--(d), lab frame).
    The neighboring droplet approaches the transported droplet,
    establishes contact, and merges with it to form a single larger
    droplet.
    }
    \label{fig:coalescence}
    \alttext{A four-frame microscopy sequence shows a neighboring oil droplet approaching the transported cargo droplet, making contact, and merging with it. The initially separate interference patterns become a single droplet pattern within less than one second.}
\end{figure*}

The steering experiment also demonstrates that an actively transported
droplet can be brought into contact with another oil droplet.
Figure~\ref{fig:coalescence} shows a representative coalescence event.
A smaller droplet initially located next to the transported cargo
droplet approaches its boundary, establishes contact, and subsequently
merges with it. The two initially distinct interference patterns are
replaced by that of a single larger droplet within less than
$1~\mathrm{s}$.

This observation shows that the JP raft can not only transport a liquid
cargo but can also bring spatially separated droplets into contact,
thereby triggering their coalescence.

